\pdfoutput=1
\documentclass[11pt,a4paper]{article}
\usepackage[margin=1in]{geometry}
\usepackage[T1]{fontenc}
\usepackage{lmodern}
\usepackage{amsmath,amssymb,amsthm,mathtools}
\usepackage{microtype}
\usepackage{tikz}
\usepackage[hidelinks]{hyperref}
\hypersetup{pdftitle={Inner product is hard for randomized PP protocols},
 pdfauthor={Henning Wunderlich}}
\allowdisplaybreaks[1]
\numberwithin{equation}{section}
\newtheorem{theorem}{Theorem}[section]
\newtheorem{lemma}[theorem]{Lemma}
\newtheorem{corollary}[theorem]{Corollary}
\newtheorem{proposition}[theorem]{Proposition}
\theoremstyle{remark}
\newtheorem{remark}[theorem]{Remark}
\newcommand{\cc}{^{\mathrm{cc}}}
\newcommand{\BP}{\mathsf{BP}\mathbin{\cdot}\mathsf{PP}\cc}
\newcommand{\MPP}{\mathsf{PP}\mathbin{\cdot}\mathsf{PP}\cc}
\newcommand{\PH}{\mathsf{PH}\cc}
\newcommand{\PSP}{\mathsf{PSPACE}\cc}
\newcommand{\IP}{\operatorname{IP}}
\newcommand{\Rpp}{R^{\mathrm{PP}}}
\newcommand{\F}{\mathbb F_2}
\newcommand{\Z}{\mathbb Z}
\newcommand{\R}{\mathbb R}
\newcommand{\E}{\mathbb E}
\newcommand{\prc}{\mathcal P}
\newcommand{\ind}{\mathbf 1}
\newcommand{\rank}{\operatorname{rank}}
\newcommand{\mc}{\operatorname{mc}}
\newcommand{\mcr}{\operatorname{mcr}}
\newcommand{\sgn}{\operatorname{sgn}}
\newcommand{\op}{\mathrm{op}}
\newcommand{\norm}[1]{\lVert #1\rVert}
\newcommand{\height}[1]{\norm{#1}_{\max}}
\newcommand{\bits}[1]{\{0,1\}^{#1}}
\title{Inner product is hard for randomized PP protocols}
\author{Henning Wunderlich\thanks{Offenbach, Germany.
E-mail: \href{mailto:HenningWunderlich@t-online.de}{\texttt{HenningWunderlich@t-online.de}}}}
\date{December 21, 2026}
\begin{document}
\maketitle

\begin{abstract}
We prove that randomized PP protocols for inner product modulo two on
$n$ bits per party have cost $\Omega(n^{1/4})$ at error $1/3$.
Consequently $\BP\subsetneq\MPP$. If an integer matrix without zero
entries agrees in sign with the Walsh--Hadamard matrix on at least
two thirds of the entries, its real rank $r$ and largest absolute
entry $U$ satisfy $\log(2+r)\log(2+U)=\Omega(\sqrt n)$.
The proof uses OpenAI's
modular approximation theorem and a multiplicity cutoff that preserves
an exponentially small signed correlation when clearing denominators.
The margin complexity remains at least $2^{\Omega(n^{1/4})}$ after
changing up to one third of the signs. Conversely, for any fixed
$0<\epsilon<1/2$ we give a randomized PP protocol of cost
$O_\epsilon(\sqrt{n\log n})$. It yields a counterexample to
Linial and Shraibman's conjecture on the rigidity of margin complexity.
\end{abstract}



\section{Introduction}

Babai, Frankl, and Simon \cite[Section~9]{BFS86} proposed studying
communication protocols with consecutive majority quantifiers. In
the same discussion they singled out inner product modulo two as a
test case for the power of counting. We ask how much one gains by
replacing a bounded-error choice of a PP protocol by a majority vote
over PP protocols. In both models an inner protocol accepts by a strict
majority of deterministic protocols. The outer majority can be decided
by a single vote, whereas bounded error requires a fixed advantage
on every input.

Consider the inner-product function
\[
  \IP_n(x,y)=\sum_{i=1}^n x_i y_i \pmod 2,
  \qquad x,y\in\bits n .
\]
A single PP protocol for $\IP_n$ requires linear cost
\cite[Theorem~11]{HR90}.
Sasaki's cyclic-majority identity, recorded by Knuth
\cite[Section~7.1.1]{Knu11}, gives a two-level majority protocol
with logarithmic cost at each level \cite[Theorem~5.5]{Wun}.
Its minimum outer advantage is $\Theta(1/n)$. Could another choice
of the inner protocols give constant advantage at polylogarithmic cost?

\begin{theorem}\label{thm:pp}
For inner product modulo two,
\[
                 \Rpp_{1/3}(\IP_n)=\Omega(n^{1/4}).
\]
In particular, $\IP\in(\MPP)\setminus(\BP)$.
\end{theorem}

Together with \cite[Theorem~4.2 and Proposition~6.1]{Wun} this gives
\begin{equation}\label{eq:chain}
 \PH\subseteq\mathsf{ZP}\mathbin{\cdot}\mathsf{PP}\cc
 \subseteq\BP\subsetneq\MPP\subseteq\PSP .
\end{equation}
This settles the question of strictness of $\BP\subseteq\MPP$ raised
in Section~6 of \cite{Wun}. Throughout, the dot denotes the outer
quantifier of that paper. By \cite[Proposition~5.13]{Wun}, even an
inverse-polylogarithmic worst-case outer advantage would suffice for
bounded-error simulation at polylogarithmic inner cost. Our lower
bound rules out such an advantage as well.

Write $H_n(x,y)=(-1)^{\IP_n(x,y)}$ and put
$\height B=\max_{x,y}|B_{xy}|$. All logarithms are to base two. Unless
specified otherwise, the input pair is uniform and the rank of a matrix
is taken over the reals. The following is the main estimate.

\begin{theorem}\label{thm:scores}
There is a constant $c>0$ such that for every sufficiently large $n$
and every $2^n$ by $2^n$ integer matrix $B$ without zero entries,
\[
 \Pr[H_n(x,y)B_{xy}<0]\le \frac13
 \quad\Longrightarrow\quad
 \log(2+\rank B)\log(2+\height B)\ge c\sqrt n .
\]
\end{theorem}

The integer hypothesis fixes the scale of the scores. In particular,
every absolute score is at least one. Section~\ref{sec:consequences}
derives the lower bounds for protocols and margin complexity. It also
gives an elementary upper bound of $O_\epsilon(\sqrt{n\log n})$ on
$\Rpp_\epsilon(\IP_n)$ for each fixed $0<\epsilon<1/2$.
Appendix~\ref{app:lean} describes the Lean proofs of both bounds and
the geometric hypothesis used for the lower bound.

\subsection{Relation to previous work}

\paragraph{Counting and rigidity.}
Babai, Frankl, and Simon \cite{BFS86} defined the communication
polynomial hierarchy and its polynomial-space analogue.
Two ingredients in the study of this hierarchy have their origins
in circuit lower bounds. Valiant \cite{Val77} introduced matrix
rigidity, and Razborov \cite{Raz86} used low-degree polynomial
approximation over $\F$ to prove a lower bound for majority.
In a subsequent manuscript Razborov \cite{Raz89} showed that suitable
finite-field rigidity bounds imply exclusion from $\PH$.
Wunderlich \cite{Wun12} strengthened this criterion using toggle
rigidity and related it to bounded-error modular communication.
Over the reals, Lokam \cite{Lok01} obtained rigidity criteria using
the probabilistic-polynomial method of Tarui \cite{Tar93}.

\paragraph{Margins and randomization.}
For one-level PP, the communication cost is comparable to logarithmic
inverse discrepancy up to an additive $O(\log n)$
\cite[Facts~3--4]{Kla03}. Linial and Shraibman
\cite[Theorem~3.1]{LS} showed that inverse discrepancy agrees with
margin complexity up to a constant factor. They defined
$\mcr(A,s)$ as the minimum margin complexity after changing at
most $s$ signs of $A$ and gave a criterion for exclusion from $\PH$
in terms of this parameter \cite[Theorem~4.4]{LS}. By
\cite[Theorem~3.6]{Wun}, a family belongs to $\BP$ exactly when
there is a polynomial $p$ such that for every input distribution
some sign matrix $A$ with $\log\mc(A)\le p(\log n)$ agrees with
the target with probability at least $2/3$. Randomization can change the
answer even at the class level. The example of Razborov and Sherstov
\cite{RS10} gives $\mathsf{PP}\cc\subsetneq\BP$ by
\cite[Corollary~4.5]{Wun}.

Put $N=2^n$. We have $\mc(H_n)=\sqrt N$
\cite[Observation~1.1 and Claim~1.4]{LS}. Theorem~5.2 of \cite{LS}
gives $\mcr(H_n,\lfloor\delta N^2\rfloor)=\Omega(\sqrt n)$ for
some constant $\delta>0$. Corollary~\ref{margin} gives a lower
bound of $2^{\Omega(n^{1/4})}$ at error $1/3$. Nevertheless,
at every fixed positive error fraction the minimum is $N^{o(1)}$.
This last observation contradicts the proposed persistence of order
$\sqrt N$ in \cite[Conjecture~6.1]{LS}. We give the argument in
Section~\ref{sec:upper} independently of the geometric lower bound.

\paragraph{From values to signs.}
Cao, Qi, and Wang \cite{CQW} and Kominers and Thaler \cite{KT}
proved $\IP\notin\PH$ from Walsh--Hadamard rigidity using the spectral
plane and character-table formula of OpenAI \cite{Fourier}.
See also the manuscript of Williams \cite[Theorems~1--3]{Wil26}.
The $\Omega(\sqrt n)$ Arthur--Merlin lower bound of
\cite[Theorem~1.4]{KT} concerns a union of rectangles for each
public string. Here a fixed outer choice permits a majority of
deterministic protocols.

Ordinary rigidity lower bounds force $S$ to have large support in
a decomposition $H_n=L+S$ with $\rank L$ small. Even bounded matrix rigidity
\cite{Ras16} counts unequal entries. Correct signs alone give no
upper bound on the support of $H_n-B$, as $B=2H_n$ illustrates.
To see quantitatively what ordinary rigidity gives, set $r=\rank B$
and $U=\height B$ under the hypotheses of Theorem~\ref{thm:scores}.
Interpolate the sign on $\{\pm1,\ldots,\pm U\}$ by a polynomial of
degree at most $2U-1$. Entrywise expansion as in Lemma~\ref{lem:recip}
gives $\rank(\sgn B)\le(1+r)^{2U-1}$.

Apply independent signed translations as in \cite[Theorem~1.5]{AW17}
and Section~\ref{sec:shifts} below. Translation preserves rank,
and at each position a uniform translate errs with probability at most $1/3$.
For a sufficiently large odd constant number of translates, their
entrywise majority has expected uniform error at most $1/100$.
Fix a choice attaining this bound. Majority on a constant number
of signs has a multilinear representation of constant degree, so
the resulting sign matrix has real rank at most $(1+r)^{O(U)}$.
Applying \cite[Theorem~1.2]{KT} over $\R$ gives
\[
                      U\log(1+r)=\Omega(\sqrt n).
\]
This comparison yields only a logarithmic protocol lower bound since
$U$ can be exponential in the cost. Theorem~\ref{thm:scores}
replaces the linear dependence on $U$ by a logarithmic one.

\paragraph{Geometric input.}
Our target consists of two crossing identity wires. Labib
\cite[Section~2]{Labib} uses their stability in the study of
approximate stabilizer rank, taking the divisible error to be zero.
We use Theorems~5.8 and~8.1 of \cite{ATG} with both a small real
error and a possibly nonzero divisible integer error.

\subsection{Outline of the proof}

Suppose the product in Theorem~\ref{thm:scores} is $o(\sqrt n)$.
Applying a rational approximation to the sign function entrywise gives a bounded matrix
$R[B]$ with correlation $\mu>1/4$ with $H_n$. We arrange that every
denominator is congruent to one modulo a large power of two. This
permits a polynomial approximation to the reciprocal in modular
arithmetic. The resulting polynomial has controlled rank, but its real
values may be very large.

We use $t$ copies and construct two matrices $W$ and $Z$. The real
estimate concerns $W$, the geometric upper bound concerns $Z$, and
$W-Z$ is highly divisible by two. A common denominator for all
entries of the tensor power could use too many bits. Instead we allot
the same multiplicity to every possible input pair and set an entry to
zero if any multiplicity exceeds its allotment. The main point is to
control the resulting loss \emph{relative} to $\mu^t$. Inclusion and
exclusion give such an estimate and, at the same time, a useful
decomposition for bounding the geometric cost.

Averaging signed translates of the two matrices gives a real
approximation to $H_{nt}$ together with a cheap modular representative.
Three conjugated diagonal operators then implement an approximate swap.
For a rectangle of suitable width the lower bound for the swap
exceeds the sum of the three upper bounds.

\section{Protocols and margin complexity}\label{sec:consequences}

\subsection{Randomized PP protocols}\label{sec:protocols}

We use weakly unbounded-error communication for PP
\cite{BFS86,HR90}. The unrestricted-error model of Paturi and Simon
\cite{PS86}, denoted by $\mathsf{UPP}\cc$, does not charge for
arbitrarily small bias. We recall the counting conventions of
\cite{Wun}. A guess protocol
$\Pi=(\Pi_1,\ldots,\Pi_s)$ is a nonempty finite list of deterministic
Boolean communication protocols. Its gap and cost are
\[
  g_\Pi(x,y)=\sum_{i=1}^s(2\Pi_i(x,y)-1),\qquad
  \operatorname{cost}(\Pi)=\lceil\log s\rceil+\max_i D(\Pi_i),
\]
where $D(\Pi_i)$ denotes the worst-case communication of $\Pi_i$.
The PP decision is $\ind[g_\Pi>0]$. A randomized PP protocol is a
distribution over finitely many such lists. Its cost is the maximum
cost in the support. We write $\Rpp_\epsilon(f)$ for the minimum cost
subject to error at most $\epsilon$ on each input.

The class $\BP$ consists of the families of polylogarithmic
$\Rpp_{1/3}$ complexity \cite[Proposition~3.3]{Wun}. In the definition
by an indexed verifier the parties have a common uniform index of
polylogarithmic length and evaluate a $\mathsf{PP}\cc$ predicate.
The operator defining $\MPP$ replaces the bounded-error condition
by acceptance on a strict majority of indices for a yes-input and on
at most half for a no-input.

\begin{proof}[Proof of Theorem~\ref{thm:pp} assuming Theorem~\ref{thm:scores}]
Suppose that a randomized PP protocol of cost $C$ computes $\IP_n$
with pointwise error at most $1/3$. Some list $\Pi$ in its support
has error at most $1/3$ under the uniform input distribution. Each
deterministic protocol of cost $d$ partitions the inputs into at most
$2^d$ transcript rectangles. Hence its signed output is a sum of at
most $2^d$ signed rectangle indicators. Summing over guesses gives
$\rank g_\Pi\le 2^C$ and $\height{g_\Pi}\le 2^C$.

Let $J$ be the all-ones matrix. The integer matrix $B=J-2g_\Pi$ is
odd entrywise, and is negative precisely when $\Pi$ accepts. This
also handles ties. Both $\rank B$ and $\height B$ are at most
$1+2^{C+1}$. Theorem~\ref{thm:scores} implies $(C+1)^2=\Omega(\sqrt n)$.
The upper bound for the two-level majority class follows from
\cite[Theorem~5.5]{Wun}.
\end{proof}

\subsection{A uniform margin lower bound}\label{sec:margin}

For a sign matrix $A$, let $\mc(A)$ be the infimum of $\max_x\|u_x\|_2\max_y\|v_y\|_2$ over real vector families satisfying $A_{xy}\langle u_x,v_y\rangle\ge 1$ for every input pair.

\begin{corollary}\label{margin}
For all sufficiently large $n$, if $\Pr[A\ne H_n]\le1/3$, then
\[
                       \log\mc(A)=\Omega(n^{1/4}).
\]
\end{corollary}
\begin{proof}
Put $m=\mc(A)\ge1$. Choose a representation of norm product at most $2m$ and normalize each individual vector to length one. This preserves $A_{xy}\langle u_x,v_y\rangle\ge1/(2m)$. For a standard Gaussian vector $g$, let
\[
  C_g(x,y)=\sgn\langle g,u_x\rangle\,\sgn\langle g,v_y\rangle .
\]
This sign matrix has rank one. The probability of distinct signs is the angle between the unit vectors divided by $\pi$, by rotational symmetry in their span. The formula also holds for parallel and antiparallel vectors. Thus
\[
 \E[A_{xy} C_g(x,y)]
 =\frac{2}{\pi}\arcsin\!\big(A_{xy}\langle u_x,v_y\rangle\big)
 \ge \frac1{\pi m}.
\]
Sum $s$ independent copies, where $s$ is the least odd integer at least $100nm^2$. Hoeffding's inequality \cite{Hoe} bounds the sign failure probability at any given entry by $\exp[-s/(2\pi^2m^2)]$. The union bound over $2^{2n}$ entries is below one. Some sum $B$ has exactly the signs of $A$ and has rank and integer height at most $s$. By Theorem~\ref{thm:scores},
\[
  (\log(2+s))^2\ge c\sqrt n .
\]
Since $\log(2+s)\le 2\log m+\log n+O(1)$, the result follows.
\end{proof}
In the notation of \cite{Wun}, writing $S_g(x,y)=(-1)^{g(x,y)}$,
the distributional margin perturbation is
\[
 \mathfrak m_\epsilon(f)
 =\max_\nu \min_{g:\Pr_\nu[g\ne f]\le\epsilon}\mc(S_g).
\]
For inner product the uniform law attains this maximum. Indeed, for
$N=2^n$ and $0\le\epsilon<1/2$,
\begin{equation}\label{eq:mcreq}
 \mathfrak m_\epsilon(\IP_n)
 =\mcr(H_n,\lfloor\epsilon N^2\rfloor).
\end{equation}
Taking $\nu$ uniform gives the lower bound. Conversely, choose a
minimizing sign matrix $A$ on the right. As in the probabilistic-rank
argument of \cite[Section~4]{AW17}, for independent uniform
$u,v\in\F^n$ put
\[
 A^{u,v}_{xy}=(-1)^{u\cdot y+v\cdot x+u\cdot v}A_{x+u,y+v}.
\]
Row and column permutations and sign flips preserve $\mc$ by relabeling
and negating the representing vectors. For each $(x,y)$, the probability
that $A^{u,v}_{xy}\ne H_n(x,y)$ equals the uniform error of $A$.
Thus for each law $\nu$ some translate has $\nu$-error at most
$\epsilon$. The translate may depend on $\nu$. This proves
\eqref{eq:mcreq}. In particular
$\log\mathfrak m_{1/3}(\IP_n)=\Omega(n^{1/4})$, giving the class
separation also by \cite[Theorem~3.6]{Wun}.

\begin{remark}[Random features for parities]\label{rem:features}
Consider the parity class $h_y(x)=H_n(x,y)$ and uniform $x$.
Its probabilistic distributional margin complexity
\cite[Definition~4]{KMS20} for bounded unit-margin loss and error
$1/3$ is at least $2^{\Omega(n^{1/4})}$. To see this, suppose a
distribution of maps $\phi$ into a real Hilbert space, with
$\|\phi(x)\|_2\le1$, satisfies
\[
 \E_\phi\inf_{\|w\|_2\le R}
 \Pr_x\!\left[h_y(x)\langle w,\phi(x)\rangle\le1\right]
 \le 1/3 \qquad\text{for every }y .
\]
Average over uniform $y$ and fix a map for which the average of the
infima is at most $1/3$. Each infimum is attained since the loss takes
only finitely many average values. The minimizing vectors $w_y$ thus
attain margin greater than one on at least two thirds of all pairs.
Restrict to the finite span of these
vectors and the images of $\phi$. Normalize the nonzero vectors and
replace zero vectors by an arbitrary unit vector. On the good pairs
the signed inner product is at least $1/R$. Apply the rounding in
Corollary~\ref{margin} with the least odd number of samples at least
$100nR^2$, taking the union bound only over the good pairs.
Oddness prevents zero entries everywhere. Theorem~\ref{thm:scores}
now gives $\log R=\Omega(n^{1/4})$. For an upper bound on probabilistic
margin complexity in terms of $\mathfrak m_\epsilon$, see
\cite[Proposition~4.7]{Wun}.
\end{remark}

\subsection{An upper bound and a counterexample}\label{sec:upper}

The following argument is independent of the lower bound. It combines
the random block flips of Kominers and Thaler
\cite[Proposition~1.3(i) and Appendix~A]{KT} with the product of
thresholds in \cite[Proposition~5.11]{Wun}. For the earlier
interpolation argument on individual bits see \cite[Appendix~A]{AW17}.
We give the protocol explicitly to account for the number of guesses.

\begin{proposition}\label{prop:upper}
For each fixed $0<\epsilon<1/2$ and $N=2^n$,
\[
 \Rpp_\epsilon(\IP_n)=O_\epsilon(\sqrt{n\log n}),\qquad
 \mcr(H_n,\lfloor\epsilon N^2\rfloor)
 \le 2^{O_\epsilon(\sqrt{n\log n})}.
\]
\end{proposition}
\begin{proof}
For $n\ge2$ put $b=\lceil\log n\rceil$, $k=\lceil n/b\rceil$.
Partition the coordinates into $k$ blocks of length at most $b$,
and write $z_i$ for the inner product modulo two on block $i$.
The outer choice is a vector $\sigma$ of $k$ independent fair bits.
Put
\[
    s=\sum_{i=1}^k\sigma_i,\qquad
    T=\sum_{i=1}^k(z_i\oplus\sigma_i).
\]
For each fixed input $T$ has distribution $\operatorname{Bin}(k,1/2)$,
and $(s+T)\bmod 2=\IP_n(x,y)$. Let $a,c$ be the least and greatest
integers $j\in[0,k]$ satisfying $|j-k/2|\le\sqrt{k/(4\epsilon)}$.
Since the variance is $k/4$, Chebyshev's inequality gives
$\Pr_\sigma[a\le T\le c]\ge1-\epsilon$. Put $d=c-a\le\sqrt{k/\epsilon}$.

For each mask form the odd integer matrix
\[
 B_\sigma(x,y)=(-1)^{s+c}\prod_{j=a+1}^{c}(2T-2j+1).
\]
If $a\le T\le c$, exactly $c-T$ factors are negative. Thus
$\sgn B_\sigma(x,y)=(-1)^{s+T}=H_n(x,y)$ on this event.
We realize $-B_\sigma$ as a gap, so that a positive gap gives output one.

For each $j$ the $k$ block tests have total vote $2T-k$.
Adding $k-j+1$ constantly accepting and $j$ constantly rejecting
protocols gives gap $2T-2j+1$ with $2k+1$ guesses.
Each block test costs at most $b+1$ bits, since Alice can send her
block and Bob can send back the masked answer. Take the Cartesian
product of the $d$ lists. For each tuple run its tests in sequence
and output the bit with signed vote equal to the product of their
votes times $(-1)^{s+c+1}$. Summing over tuples gives the required
gap. For an empty product use one constant vote. The cost for every
mask is at most
\[
 C=d\bigl(\lceil\log(2k+1)\rceil+b+1\bigr)
   =O_\epsilon(\sqrt{n\log n}).
\]
The distribution over masks is the outer randomization of
Section~\ref{sec:protocols}, so only this inner cost is charged. The probability
estimate holds separately for every input.

By averaging, fix a mask with uniform error at most $\epsilon$.
As in the proof of Theorem~\ref{thm:pp}, write its negated gap as
\[
 B_\sigma(x,y)=\sum_{i=1}^q \eta_i\ind_{X_i}(x)\ind_{Y_i}(y),
 \qquad \eta_i\in\{-1,1\},\quad q\le 2^C.
\]
The vectors $(\eta_i\ind_{X_i}(x))_i$ and $(\ind_{Y_i}(y))_i$
have norms at most $\sqrt q$. Their inner products have absolute
value at least one, so $\mc(\sgn B_\sigma)\le q$.
\end{proof}

\begin{corollary}\label{cor:LS}
The Walsh--Hadamard matrices give a counterexample to
Conjecture~6.1 of Linial and Shraibman \cite{LS}.
\end{corollary}
\begin{proof}
The conjecture asks, for each $c_1>0$, for constants $c_2,c_3>0$
such that all $N$ by $N$ sign matrices $A$ satisfy
\[
 \mc(A)\ge c_1\sqrt N
 \quad\Longrightarrow\quad
 \mcr(A,\lfloor c_2N^2\rfloor)\ge c_3\sqrt N .
\]
Set $c_1=1/2$ and take $A=H_n$. To check $\mc(H_n)=\sqrt N$ directly,
use its rows and the standard basis for the upper bound. For any
feasible representation with row matrices $U,V$, orthogonality gives
\[
 N^2\le\langle H_n,UV^{\mathsf T}\rangle_F
 \le\sqrt N\,\|U\|_F\|V\|_F
 \le N^{3/2}\max_x\|u_x\|_2\max_y\|v_y\|_2 .
\]
For any proposed $c_2,c_3>0$, choose
$\epsilon=\min\{c_2/2,1/4\}$. By monotonicity in the number of
allowed changes and Proposition~\ref{prop:upper},
\[
 \mcr(H_n,\lfloor c_2N^2\rfloor)
 \le 2^{O_\epsilon(\sqrt{n\log n})}
 =N^{o(1)}<c_3\sqrt N
\]
for all sufficiently large $n$. Even the choice $b=1$ in the proof
of Proposition~\ref{prop:upper} gives $2^{O_\epsilon(\sqrt n\log n)}$,
which already suffices for this contradiction.
\end{proof}

\section{The geometric lower bound}\label{sec:geometry}

A tensor has one finite-dimensional factor at each of finitely many
sites in the Euclidean plane. Factors at the same site are grouped
by tensor product. A wire with $d$ possible labels between $p$ and $q$
is the tensor $\sum_{i=1}^d e_i^{(p)}\otimes e_i^{(q)}$. Local maps
can copy basis labels, impose equality constraints, and insert
coefficients depending on all labels present at the site.

Write $\prc$ for the supremum of the ordinary spectral values over
complex systems on the whole plane, denoted by $\mathcal P_2$ in
\cite[Theorem~8.1]{ATG}. We use the following rules from
\cite[Part~IV, \emph{Combining tensors and moving indices}]{ATG}.
\begin{enumerate}
\item A wire has value $\norm{p-q}_2\log d$. Tensoring two placed
tensors gives value at most the sum of their values.
\item Applying a linear map at each site cannot increase the value.
This includes contracting two legs at a common site. Adjoining
trivial factors and multiplying by a nonzero scalar preserve the
value. The zero tensor has value $-\infty$.
\item For $a$ tensors of the same format at sites $S$ with convex
hull of semiperimeter $\Delta(S)>0$,
\begin{equation}\label{eq:sum}
 \prc\left(\sum_{i=1}^a T_i\right)
 \le \max_i\prc(T_i)+\Delta(S)\log a .
\end{equation}
\end{enumerate}
For instance, the last rule follows by taking a direct sum, using
additivity of the spectral point on direct sums and then identifying
the summands locally. The tensor product rule is an inequality for
the supremum, even though each individual spectral value is additive.
The use of the whole plane permits auxiliary sites in a construction.
We contract them before applying \eqref{eq:sum}.

\subsection{Two crossing wires}

Let $N=2^\ell$. Place the input legs of the swap
$Y\lvert x,y\rangle=\lvert y,x\rangle$ at the upper corners of a
rectangle of height three and width $0<w\le 1$. Place the two output
legs at the corresponding lower corners. Each label has $N$ possible
values. Thus $Y$ is the product of the two diagonal wires, of total
value $W_{\rm sw}=2\ell\sqrt{9+w^2}$. Its Frobenius norm is
$\norm{Y}_F=N$, since $Y$ is a permutation on $N^2$ basis elements.

\begin{lemma}\label{lem:swap}
Let $\ell\ge1$ and suppose $Y=X+L+G$, where
\[
 X\in 2^{-6\ell}\Z,\qquad G\in 2^{6\ell}\Z,\qquad
                  \norm L_F\le \norm Y_F/64.
\]
Here and below membership of a matrix in a scalar lattice is entrywise.
Then $\prc(X)\ge W_{\rm sw}-32$.
\end{lemma}
\begin{proof}
Theorem~5.8 of \cite{ATG} supplies a modular spectral $2$-flat.
In Theorem~8.1 of \cite{ATG} take the two shared labels just described,
radix $D=2$, and $B=Q=6\ell$. Put
\[
 \epsilon=\frac{\norm L_F}{\norm Y_F},\quad
 \alpha=\log(1+3\epsilon),\quad
 \beta=\frac{B}{B+Q}=\frac12,\quad \theta=1-\alpha-\beta .
\]
Then $\alpha\le\log(67/64)<1/4$, so $\theta\ge 1/4$.
With $K_A=\max(0,\prc(A)-W_{\rm sw})$ and $K_0=0$ the theorem gives
\[
 \theta(W_{\rm sw}-\prc(X))\le
 \alpha K_L+\beta K_G+(3+w)\mathsf h(\theta,\alpha,\beta),
\]
where $\mathsf h$ is Shannon entropy in bits.

The two diagonals meet at the center $o$. Sending each of the four
labels to $o$ and applying an arbitrary linear functional there
constructs every tensor of the indicated format at cost at most
$4\ell\sqrt{9+w^2}/2=W_{\rm sw}$. This is the common-center bound
in \cite[Theorem~8.1]{ATG}. In particular $K_L=K_G=0$ regardless
of the magnitudes in $G$. The remaining loss is at most
$16\log 3<32$.
\end{proof}

We will bound $\prc(X)$ from above by constructing three operators
on rectangles of height one. Stacking the rectangles identifies
the output sites of each operator with the input sites of the next.
Ordinary matrix multiplication is then a local contraction at each
of the identified sites.

\section{Clearing denominators in a tensor power}\label{sec:cut}
Suppose Theorem~\ref{thm:scores} fails. Along a sequence $n\to\infty$ there are integer scores $B$ of rank $r$ and height $U=\|B\|_{\max}$, with no zeros and error at most $1/3$, for which
\[
  \log(2+r)\log(2+U)=o(\sqrt n).
\]
Since $r\ge1$, we have $\log^2(2+U)=o(n)$. Along this sequence choose
\[
 \lambda=2^{-10},\qquad K=2^{\,2^{24}},\qquad
 b=\left\lfloor\frac{n}{100K}\right\rfloor,\qquad w=\frac{30}{\sqrt n}.
\]
Here $K$ is an absolute constant, however large. We take $n$ large enough that $0<w\le1$ and $b\ge n/(200K)$.

\subsection{Approximating the sign}
Let $u=\lceil\log U\rceil$, $d=6(u+1)$ and define
\[
 \Phi(z)=\prod_{j=0}^{u}(z+2^j)^6,\qquad
 P(z)=\Phi(z)-\Phi(-z),\qquad Q(z)=\Phi(z)+\Phi(-z).
\]
This is the rational sign construction used in \cite[Appendix~A]{Wun}, following Beigel, Reingold, and Spielman \cite{BRS}. For $1\le z\le U$ at least one $2^j$ is within a factor two of $z$. Consequently $\Phi(-z)/\Phi(z)\le3^{-6}$. The case $z<0$ follows by symmetry.

Modify this function by setting
\[
 A(z)=2^b P(z),\qquad D(z)=1+2^b Q(z),\qquad R(z)=A(z)/D(z).
\]
For an attained integer $v$, $1\le Q(v)\le2(2^{u+1})^d$ and $\log Q(v)=o(n)$. Thus $\log Q(v)\le b-1$ eventually, uniformly over $v$. For all sufficiently large $n$,
\[
 1\le D(v)\le 2^{2b},\qquad D(v)\equiv1\pmod{2^b},
 \qquad 0.99\le \sgn(v)R(v)\le1 .
\]
Indeed, changing $P/Q$ to $R$ multiplies it by $2^b Q/(1+2^b Q)$. Thus
\[
 \mu=\E_{x,y}[H_n(x,y) R(B_{xy})]\ \ge\ (2/3)\cdot0.99-1/3>1/4 .
\]

The added one in $D$ ensures that each power of $1-D$ contributes
at least $b$ factors of two. We will use this fact in the next section.

\subsection{The multiplicity cutoff}

Let $\mathcal A=\bits n\times\bits n$, $m=|\mathcal A|=2^{2n}$,
$t=m^2$, and $\ell=nt$. An input on $\ell$ bits per party gives a
word $z=(z_1,\ldots,z_t)$ with $z_i=(x_i,y_i)\in\mathcal A$.
Under the uniform law the letters are independent and uniform. For
$a\in\mathcal A$ put $D_{a}=D(B(a))$ and
$\xi(a)=H_n(a)R(B(a))$. Thus $|\xi|\le 1$ and $\E\xi=\mu$.

For $J\subseteq[t]$ let $c_a(J)$ count the occurrences of $a$ in $J$.
Put $h=Km$ and define
\[
 f(J)=\prod_{a\in\mathcal A}\ind[c_a(J)\le h],\qquad F=f([t]).
\]
We suppress the dependence on the word $z$. The same cap $h$ is
used for every letter, even when several letters give the same score.

\begin{lemma}\label{lem:cut}
For $I\subseteq[t]$ define
\[
 g_I=\sum_{J\subseteq I}(-1)^{|I|-|J|}f(J),\qquad
 F_0=\sum_{|I|\le\lambda t} g_I .
\]
Then $g_I$ depends only on the letters in $I$, and
\begin{align}
  \E\left[F\prod_{i=1}^t\xi(z_i)\right]&=\mu^t(1+o(1)), \label{eq:corr}\\
  \Pr[F\ne F_0]&\le 2^{-16000t}.\label{eq:rare}
\end{align}
\end{lemma}
\begin{proof}
Summing over $I$ gives $F=\sum_{I\subseteq[t]}g_I$, since the
coefficient of $f(J)$ in this sum is $(1-1)^{t-|J|}$. In particular
$g_\varnothing=1$, and $|g_I|\le 2^{|I|}$.

Suppose a letter occurs between one and $h$ times in $I$. Fix a
position with that letter. Adding or removing this position cannot
change $f(J)$ for $J\subseteq I$. Pairing the terms that differ at
this position gives $g_I=0$. Hence if $g_I\ne0$ and $j=|I|>0$, then
$j>Km$ and fewer than $j/(Km)$ distinct letters occur in $I$.

For a fixed $I$ of size $j>0$, all its letters must therefore lie
in some subset of $\mathcal A$ of relative size below $j/(Kt)$.
For each fixed subset the probability of this event is at most
$(j/(Kt))^j$. A union bound gives
\begin{equation}\label{eq:hit}
          \Pr[g_I\ne0]\le 2^m\left(\frac{j}{Kt}\right)^j .
\end{equation}
The unselected positions are independent of $g_I$ and of the letters
in $I$. Their contribution to the signed expectation is exactly
$\mu^{t-j}$. Thus, using $\binom tj\le(\mathrm e t/j)^j$,
\begin{align*}
 \frac{\left|\E[F\prod_i\xi(z_i)]-\mu^t\right|}{\mu^t}
 &\le \sum_{j>Km}^t\binom tj 2^j\mu^{-j}
                2^m\left(\frac{j}{Kt}\right)^j\\
 &\le 2^m\sum_{j>Km}\left(\frac{2\mathrm e}{K\mu}\right)^j=o(1).
\end{align*}
Indeed $2\mathrm e/(K\mu)<1/4$. For \eqref{eq:rare}, apply
\eqref{eq:hit} to every $I$ of size greater than $\lambda t$.
The resulting bound is $2^{m+t}K^{-\lambda t}\le2^{-16000t}$ since
$\lambda\log K=16384$ and $m\le t$.
\end{proof}

Define
\[
 D_*=\prod_{a\in\mathcal A}D_a^h,\qquad
 B_0=\lfloor\log D_*\rfloor,\quad \sigma=2^{-B_0},\quad
 W(x,y)=\sigma D_* F\prod_{i=1}^t R(B(z_i)).
\]
We have $1\le\sigma D_*<2$ and $B_0\le 2bmh=2bKt\le\ell/10$.
For $F=1$, the product $\prod_i D_{z_i}$ divides $D_*$. For $F=0$
the entry vanishes. Since $H_\ell=H_n^{\otimes t}$, \eqref{eq:corr}
gives, for all sufficiently large $n$,
\begin{equation}\label{eq:W}
 W\in2^{-B_0}\Z,\qquad \height W\le 2,\qquad
 \mu_t:=\E[H_\ell(x,y)W(x,y)]\ge4^{-t}.
\end{equation}
For the last inequality we used the fixed lower bound on $\mu$
strictly greater than $1/4$. An additive $o(1)$ error in
\eqref{eq:corr} would not suffice.

\section{A modular approximation of small geometric cost}

\subsection{The reciprocal polynomial}

Write $A_i=A(B(z_i))$, $D_i=D_{z_i}$, and $D^{(i)}=\prod_{p=1}^i D_p$.
In this subsection an integer subscript on $D$ indexes a position. Define, for $i,k\ge0$,
\[
 S_{i,k}=\sum_{\substack{j_1,\ldots,j_i\ge0\\\sum_a j_a\le k}}
                      \prod_{a=1}^i(1-D_a)^{j_a},\qquad
 V_{i,k}=\left(\prod_{a=1}^i A_a\right)S_{i,k}.
\]
Thus $S_{0,k}=1$. Put $S_{i,-1}=V_{i,-1}=0$. The matrix $V_{i,k}$
has one argument of $i\,n$ bits for each party.

\begin{lemma}\label{lem:recip}
Put $M_0=(1+r)^d$. For all $i,k\ge0$,
\[
  1-D^{(i)}S_{i,k}\in 2^{b(k+1)}\Z,\qquad
             \rank V_{i,k}\le (2M_0)^{i+k}.
\]
\end{lemma}
\begin{proof}
Splitting according as $j_i=0$ or $j_i>0$ gives, for $i\ge1$,
\[
 S_{i,k}=S_{i-1,k}+(1-D_i)S_{i,k-1}.
\]
Hence $E_{i,k}=1-D^{(i)}S_{i,k}$ satisfies
\[
 E_{i,k}=D_i E_{i-1,k}+(1-D_i)E_{i,k-1}.
\]
Here $E_{0,k}=0$ for $k\ge0$ and $E_{i,-1}=1$. Induct on $i+k$,
using $2^b\mid(1-D_i)$.

For an entrywise polynomial $p[B]$ of degree at most $d$ the rank
is at most $(1+r)^d$. Indeed, expand a separated sum of length $r$
for $B$ and group the monomials of degree at most $d$ in its $r$
terms. There are at most $(1+r)^d$ such monomials, by padding
products with ones. Thus both $A_i$ and $1-D_i$ considered on one
block have rank at most $M_0$. Extending them to additional blocks
by tensoring with all-ones matrices preserves rank. The entrywise
product of matrices of ranks $a$ and $b'$ has rank at most $ab'$,
by multiplying separated sums. From
\[
 V_{i,k}=A_i V_{i-1,k}+(1-D_i)V_{i,k-1}
\]
with entrywise multiplication and the indicated extensions, each term
has rank at most $M_0(2M_0)^{i+k-1}$ by induction. This proves the
second assertion, including the initial case $V_{0,k}=1$.
\end{proof}

Set
\[
 J_0=\lceil20\ell/b\rceil,\qquad V=V_{t,J_0},\qquad Z=\sigma D_*FV .
\]
When $F=1$ the quotient $D_*/D^{(t)}$ in the following identity is an integer.
\[
 W-Z=2^{-B_0}\left(\prod_{i=1}^t A_i\right)
     \frac{D_*}{D^{(t)}}(1-D^{(t)}S_{t,J_0}).
\]
When $F=0$ both entries vanish. Since $B_0\le \ell/10$,
Lemma~\ref{lem:recip} gives
\begin{equation}\label{eq:grid}
       Z\in2^{-B_0}\Z,\qquad W-Z\in2^{19\ell}\Z .
\end{equation}
Moreover $J_0/t\le4000K+1$ and $d\log(1+r)=o(\sqrt n)$ along the
sequence from Section~\ref{sec:cut}. It follows that
\begin{equation}\label{eq:rank}
 \frac wt\log(1+\rank V)
 \le\frac wt\left(1+(t+J_0)(1+d\log(1+r))\right)=o(1).
\end{equation}

\subsection{The cost of a diagonal operator}

\begin{lemma}\label{lem:gate}
Let $C(M)$ be the diagonal operator with diagonal $M_{xy}$ indexed by
$(x,y)$. On a rectangle of height one and width $w$, with each output
directly below its corresponding input, $\prc(C(Z))\le 2\ell+5t$
for all sufficiently large $n$.
\end{lemma}
\begin{proof}
Decompose
\[
  Z=\sigma D_*\sum_{|I|\le\lambda t} g_I V + E,
  \qquad E=\sigma D_*(F-F_0)V .
\]
Here products are entrywise. The geometric rules permit arbitrary complex coefficients. The lattice conditions in Lemma~\ref{lem:swap} are imposed on the final operator.
The horizontal rank bound and the half-height estimate for the sparse
term parallel the rectangle decompositions of
\cite[Section~1.3 and Figure~2]{KT}. Here the selected blocks also
pass through a common center to insert the coefficient $g_I$.

\begin{figure}[ht]
\centering
\begin{tikzpicture}[x=1cm,y=1cm,thick,font=\footnotesize]
\foreach \x/\title in {0/Unselected blocks,5.1/Selected blocks,10.2/Exceptional entries}{
 \begin{scope}[xshift=\x cm]
 \draw[gray!45,dashed] (0,0) rectangle (3,1.9);
 \foreach \i/\j in {0/0,3/0,0/1.9,3/1.9}{\fill[black] (\i,\j) circle(1.7pt);}
 \node[anchor=north] at (1.5,-.05){\title};
 \end{scope}}
\draw[black,very thick] (0,0)--(0,1.9) (3,0)--(3,1.9);
\draw[black,thick] (0,1.9)--(3,1.9) node[midway,above] {rank index};
\draw[black,very thick] (5.1,0)--(8.1,1.9) (5.1,1.9)--(8.1,0);
\fill[black] (6.6,.95) circle(2.8pt);
\draw[black] (10.2,0)--(11.7,.475)--(13.2,0) (10.2,1.9)--(11.7,1.425)--(13.2,1.9);
\draw[black,very thick] (11.7,.475)--(11.7,1.425);
\fill[black] (11.7,.475) circle(2pt) (11.7,1.425) circle(2pt);
\end{tikzpicture}
\caption{The first two constructions are used together for a term $g_I V$. The third handles the sparse remainder. Each dot inside a rectangle denotes a local map. The drawings are schematic.}\label{fig:route}
\end{figure}
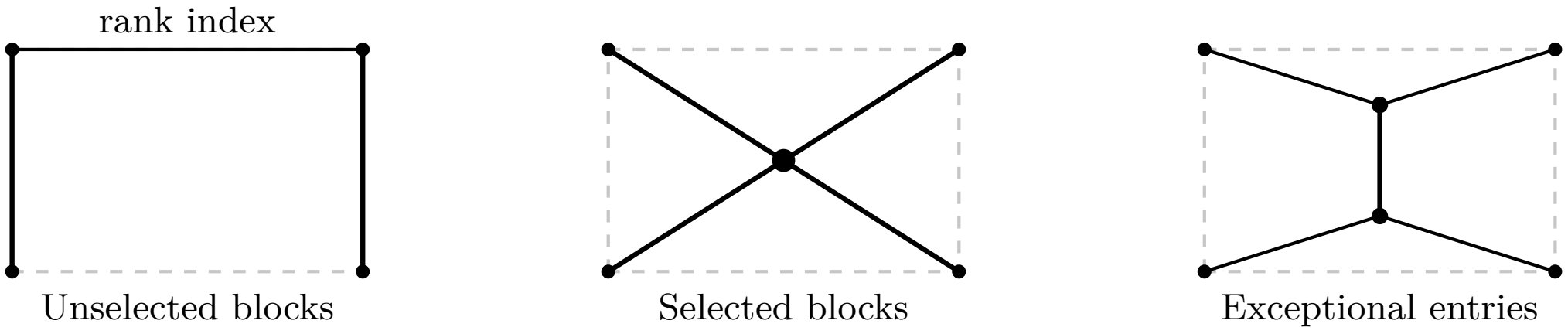

For the term $g_I V$ use the first two networks in Figure~\ref{fig:route}. Route the $t-|I|$ unselected blocks vertically. For the selected blocks, each half-diagonal carries $n|I|$ bits. At the center use the local tensor
\[
   \mathbf1_{\{x_I=x'_I\}}\mathbf1_{\{y_I=y'_I\}}g_I(x_I,y_I).
\]
The two equality constraints connect each selected input to its own output. A top horizontal wire supplies the same index $a$ to both upper corners in a decomposition $V=\sum_a u_a(x)v_a(y)$. The corners receive the complete $x$ and $y$, respectively, so their local maps can insert $u_a(x)$ and $v_a(y)$. Using \eqref{eq:rank} and $\sqrt{1+w^2}\le 1+w^2/2$, the total cost is at most
\begin{align*}
 2n(t-|I|)+2n|I|\sqrt{1+w^2}+w\log(1+\rank V)
 &\le 2\ell+900\lambda t+t\\
 &\le 2\ell+2t.
\end{align*}
Contract the auxiliary sites before summing. The four remaining terminals have semiperimeter $1+w$. Hence the sum over $I$ costs at most $(1+w)t\le2t$ more. This bounds the entire uncorrected tensor by $2\ell+4t$.

By \eqref{eq:rare} the difference $E$ is supported on $\mathcal E=\{F_0\ne F\}$, which has at most $2^{2\ell-16000t}$ entries. Give each such pair its own index on the central vertical segment of length $1/2$. Its endpoints send the two labels to the adjacent corners and one inserts the coefficient. If this tensor is nonzero its cost is at most
\[
 \tfrac12(2\ell-16000t)+4\ell\sqrt{1/16+w^2/4}
 \le 2\ell-8000t+2\ell w^2 =2\ell-6200t .
\]
Adding the correction costs at most $1+w\le2$ above the larger bound. For large $t$,
\[
                       \prc(C(Z))\le 2\ell+5t.\qedhere
\]

\end{proof}

\section{From a diagonal operator to the swap}

\subsection{Signed translates}\label{sec:shifts}

We use the random self-reduction of \cite[Theorem~1.5]{AW17},
also used in \cite[Section~4, equation~(11)]{CQW}. Applying the
same shifts and dyadic multiplier to $W$ and $Z$ will preserve
the divisibility of their difference up to a controlled loss.
For $u,v\in\F^\ell$ define
\[
  (T_{u,v}A)_{xy}
   =(-1)^{u\cdot y+v\cdot x+u\cdot v}A_{x+u,y+v}.
\]
Permuting both copies of each index and inserting the signs at the
input sites realizes this operation on $C(A)$ by invertible local
maps. Moreover $H_\ell(x,y)(T_{u,v}A)_{xy}$ equals
$H_\ell(x+u,y+v)A_{x+u,y+v}$.

\begin{lemma}\label{lem:average}
There exist matrices $M,P_*$ on $\ell$-bit inputs satisfying
\begin{align}
 \height{M-H_\ell}&=o(1),& \prc(C(P_*))&\le 2\ell+17t,\label{eq:real}\\
 M,P_*&\in 2^{-\ell}\Z,& M-P_*&\in 2^{18\ell}\Z .\label{eq:pair}
\end{align}
\end{lemma}
\begin{proof}
Put $q=2^{6t}$, $\alpha_t=2^{-t}\lfloor 2^t/\mu_t\rfloor$. Choose
$q$ independent uniform pairs of shifts. With the same translations
in both sums let
\[
 M=\frac{\alpha_t}q\sum_{i=1}^{q} T_i W,\qquad
 P_*=\frac{\alpha_t}q\sum_{i=1}^{q} T_i Z .
\]
By Lemma~\ref{lem:gate} and \eqref{eq:sum}, the cost of the second
diagonal operator is at most $2\ell+5t+(1+w)6t\le 2\ell+17t$.
The common multiplier has at most $7t$ binary denominator bits.
Since $B_0+7t\le\ell$ for large $n$, \eqref{eq:W} and \eqref{eq:grid}
give \eqref{eq:pair} for every realization.

At a fixed cell, $\E M_{xy}=\alpha_t\mu_t H_\ell(x,y)$ and
$0\le 1-\alpha_t\mu_t\le2^{1-t}$. Each scaled summand
$\alpha_t(T_iW)_{xy}$ has absolute value at most $2\cdot 4^t$ by
\eqref{eq:W}. Hence Hoeffding's inequality and a union bound give
\[
 \Pr\big[\height{M-\E M}>2^{-t/2}\big]
 \le 2^{2\ell+1}\exp\left(-\frac{2q\,2^{-t}}{(4\cdot 4^t)^2}\right)
 = 2^{2\ell+1}\exp(-2^t/8)=o(1),
\]
since $\ell=nt$ and $t=2^{4n}$. Fix a choice with
$\height{M-H_\ell}\le2^{-t/2}+2^{1-t}$.
\end{proof}

\subsection{Three conjugations}

The controlled additions below use the Fourier conjugation in the
proof of the weighted-swap lemma in \cite[Section~2]{Fourier}.
Three additions give an ordinary swap, the product of two shared
labels required in Lemma~\ref{lem:swap}.

\begin{proof}[Completion of the proof of Theorem~\ref{thm:scores}]
Let $\mathcal W=N^{-1/2}H_\ell$, with $N=2^\ell$. For a matrix $A$
write
\begin{align*}
 U_1(A)=U_3(A)&=(I\otimes\mathcal W)C(A)(I\otimes\mathcal W),\\
 U_2(A)&=(\mathcal W\otimes I)C(A)(\mathcal W\otimes I).
\end{align*}
Orthogonality of the characters gives
\[
 \frac1N\sum_{z\in\F^\ell}(-1)^{(y+x+y')\cdot z}
                 =\ind[y'=x+y].
\]
Thus $U_1(H_\ell)$ adds the first register to the second, and
$U_2(H_\ell)$ adds the second to the first. In sequence the three
ideal operators act by
\[
 (x,y)\longmapsto(x,x+y)\longmapsto(y,x+y)\longmapsto(y,x).
\]
Their product is the swap $Y$.

Fix the pair from Lemma~\ref{lem:average}. Write
$V_i=U_i(M)$, $X_i=U_i(P_*)$, $\widehat Y=V_3V_2V_1$, and
$X=X_3X_2X_1$. Put $\delta=\height{M-H_\ell}$. Orthogonal
conjugation preserves operator norm. Thus
$\norm{V_i-U_i(H_\ell)}_{\op}\le\delta$ and
$\norm{V_i}_{\op}\le1+\delta$. Telescoping the product gives
\[
 \frac{\norm{\widehat Y-Y}_F}{\norm Y_F}
 \le\norm{\widehat Y-Y}_{\op}
 \le\delta((1+\delta)^2+(1+\delta)+1)=o(1).
\]
Here the first inequality uses the $N^2$ columns and
$\norm{Y}_F=N$. The uniform estimate permits the same matrix $M$
in all three positions.

Each conjugation contributes the scalar $1/N$ from its two Walsh
factors. All remaining coefficients of the conjugating matrices
are integers after removing these factors. By \eqref{eq:pair},
\[
 V_i,X_i\in2^{-2\ell}\Z,\qquad V_i-X_i\in2^{17\ell}\Z.
\]
In particular $X\in 2^{-6\ell}\Z$. In the identity
\[
 \widehat Y-X=(V_3-X_3)V_2V_1+
          X_3(V_2-X_2)V_1+X_3X_2(V_1-X_1)
\]
each term belongs to $2^{13\ell}\Z$. Apply Lemma~\ref{lem:swap} to
$Y=X+(Y-\widehat Y)+(\widehat Y-X)$.

For the upper bound, all conjugating maps act locally at the four
corners. The constructions for $C(P_*)$ work at each of the three
placements. Tensoring and contracting as in Section~\ref{sec:geometry}
gives
\[
  6\ell+51t\ \ge\ \prc(X)\ \ge\ 2\ell\sqrt{9+w^2}-32 .
\]
But $\ell w^2=900t$ and $w\le1$, so
\[
 2\ell(\sqrt{9+w^2}-3)=\frac{1800t}{\sqrt{9+w^2}+3}>280t .
\]
This is a contradiction.
\end{proof}

\section{Remaining questions}

Theorem~\ref{thm:pp} and Proposition~\ref{prop:upper} leave the gap
\[
  \Omega(n^{1/4})\le\Rpp_{1/3}(\IP_n)\le O(\sqrt{n\log n}).
\]
Can one improve the exponent $1/4$? The current argument bounds
each logarithm in Theorem~\ref{thm:scores} separately by $O(C+1)$.

The sign-rank of a sign matrix is the least rank of a real matrix
with those signs. Forster \cite{For02} proved a lower bound of
$\sqrt N$ for the unperturbed $H_n$, where $N=2^n$. Amano
\cite{Ama26} gives an upper bound of the same order. For any real
matrix $B$ without zero entries agreeing in sign with $H_n$ on at
least two thirds of the inputs, the proof of \cite[Claim~5.7]{LS}
applied after scaling the smallest magnitude to one gives
\[
 \sqrt{\rank B}\,\frac{\height B}{\min_{x,y}|B_{xy}|}
 \ge \mc(\sgn B)\ge 2^{\Omega(n^{1/4})},
\]
where the last step uses Corollary~\ref{margin}.
The ratio can be arbitrarily large. In general even sign-rank three
is compatible with exponentially small discrepancy
\cite[Theorem~1.4]{HHL22}.

Does the sign-rank after up to $N^2/3$ sign changes exceed
$2^{(\log n)^k}$ for every fixed $k>0$ and all sufficiently large $n$?
By the signed translations used to prove \eqref{eq:mcreq}, the minimum here
equals the $1/3$-probabilistic sign-rank of $H_n$ in the sense of
\cite[Appendix~D]{AW17}. Indeed, translating any feasible sign
matrix preserves sign-rank and gives pointwise error at most $1/3$,
and averaging gives the converse. The approximate sign-rank of
\cite[Section~1.3]{BHKR26} additionally fixes the column vectors
across the random choices. The sharp $\Theta(\sqrt n)$ bound on
logarithmic rank in \cite[Theorem~1.5]{CQW} concerns agreement of
values over $\mathbb F_3$.

Finally, the witness in \eqref{eq:chain} belongs to the two-level
majority class. Separating that class from $\PSP$ requires a
different witness.

\appendix
\section{Lean formalization and geometric input}\label{app:lean}

The ancillary files use Lean~4.19.0 and Mathlib v4.19.0.
The main declaration for the lower bound is
\[
 \texttt{IPProof.ip\_not\_in\_bp\_pp}\ :\
 \texttt{RectangleInput}\ \to\ \neg\,\texttt{InBPPP},
\]
where the hypothesis is in \texttt{IPProof.Geometry} and the conclusion uses
\texttt{IPProof.Communication}. This appendix specifies the external hypothesis and
derives it mathematically. The formal lower bound begins with that hypothesis.
The proofs of the external geometric theorems are outside its scope.

\subsection{The rectangle specialization}

For each positive integer $\ell$ and each $0<w\le 1$, the predicate
\texttt{RectangleInput} asks for two real-valued functions $p$ and $q$.
The first evaluates diagonal operators on the rectangle of height one.
The second evaluates arbitrary operators on the rectangle of height three.
Both rectangles have width $w$. The structure \texttt{Prices} and the
predicate \texttt{ModularComparison} in \texttt{Prices.lean} give the
requirements. We verify them using the ordinary whole-plane supremum
of Section~\ref{sec:geometry}.

Take $p(M)=\prc(C(M))$ and $q(X)=\prc(X)$ at the respective placements,
assigning value zero to a zero tensor for these two functions. Nonzero
tensors have nonnegative value, since a local restriction can select a
nonzero entry. Thus this convention preserves the upper bounds below.
Only nonnegative common bounds are used in a sum, including an empty
sum. Replacing $-\infty$ by zero can only weaken the required modular
lower bound and leaves the excess of a zero error equal to zero.

\begin{enumerate}
\item The requirement \texttt{center} is $q(X)\le
4\ell\sqrt{9+w^2}/2$. It follows by routing all four indices to the
center as in Lemma~\ref{lem:swap}.

\item For \texttt{star}, let $e$ split an $\ell$-bit word bijectively
into $j$ and $\ell-j$ bits, and write $e_1$ for the first part.
The required estimate is
\[
 p\left(\left(F(e_1(x),e_1(y))\sum_{a\in A}u_a(x)v_a(y)\right)_{x,y}\right)
 \le 2(\ell-j)+2j\sqrt{1+w^2}+w\log R
\]
for $1\le R$ and $|A|\le R$. The first two networks in
Figure~\ref{fig:route} implement exactly this tensor. Local basis
changes implement $e$ and its inverse. Each of the four half-diagonals
carries $j$ bits. Equality at the center preserves the selected labels
and inserts $F$. The top wire carries $a$ and its endpoints supply
the factors $u_a$ and $v_a$. No condition on the functions is needed.

\item For \texttt{central}, if $S$ contains at most $2^k$ pairs, then
the matrix with coefficient $c(z)$ at $z\in S$ and zero elsewhere
has price at most $k/2+4\ell\sqrt{1/16+w^2/4}$. The last network in
Figure~\ref{fig:route} has a central wire of length $1/2$ with alphabet
$S$, and four wires of length $\sqrt{1/16+w^2/4}$, one to each corner.
The endpoints decode the common pair. For $S=\varnothing$ the matrix
is zero.

\item The rule \texttt{relabel} allows independent permutations of
rows and columns and multiplication by a row factor and a column
factor. Use the same permutations at the corresponding inputs and
outputs and insert the factors at the two input corners. The rules
\texttt{finite\_sum} and \texttt{binary} are \eqref{eq:sum} for at
most $2^k$ summands and for two summands, respectively.

\item The rule \texttt{contract} bounds the price of a product of
three layers by the sum of their diagonal prices. Each layer has the
form $aUC(M)V$ where both $U$ and $V$ are tensor products of two
single-register matrices. Their factors are local at their respective
corners. Whole-plane suprema are invariant under translating a
placement, by reindexing all systems. We may therefore position the
layers one below another and contract the adjacent sites. This proves
the rule even for singular local maps.
\end{enumerate}

Finally \texttt{ModularComparison} requires, for arbitrary integers
$B\ge0$, $Q\ge1$ and $Y=X+L+G$ with $X\in 2^{-B}\Z$ and
$G\in 2^Q\Z$, the inequality
\[
 \theta(W_{\rm sw}-q(X))\le
 \alpha\max(0,q(L)-W_{\rm sw})+\beta\max(0,q(G)-W_{\rm sw})
 +(3+w)\mathsf h(\theta,\alpha,\beta)
\]
whenever $\theta>0$. Here $\alpha=\log(1+3\norm L_F/\norm Y_F)$,
$\beta=B/(B+Q)$ and $\theta=1-\alpha-\beta$. This is precisely the
two-wire instance of \cite[Theorem~8.1]{ATG} with radix two, using the
modular plane of \cite[Theorem~5.8]{ATG}. This completes the deduction
of \texttt{RectangleInput} from the external results and the ordinary
spectral rules.

\subsection{What is checked}

The Lean proof specializes to $B=Q=6\ell$, eliminates both excesses,
bounds the entropy and derives the geometric contradiction. The
declaration \texttt{IPProof.integer\_tradeoff} proves
Theorem~\ref{thm:scores} with a variable upper bound on the height.
The declaration \texttt{IPProof.quantitative} gives
$c\sqrt n\le(C+3)^2$ for every admissible cost $C$ and all
sufficiently large $n$. The finite proof uses a simultaneous sampling
bound of $1/1024$ in place of the vanishing entrywise error in
Lemma~\ref{lem:average}. This suffices for the error tolerance $1/64$
in Lemma~\ref{lem:swap}.

The predicate \texttt{InBPPP} uses distributions with arbitrary real
probabilities on finite lists of deterministic binary communication
trees. The charge condition for a nonempty list of length $s$ with
maximum tree depth $d$ is $s2^d\le 2^C$. It asks for pointwise error
at most $1/3$ and cost at most $\lfloor\log n\rfloor^k$ eventually,
for some $k$. This is the protocol formulation in
\cite[Proposition~3.3]{Wun}. The cited equivalence with indexed
verifiers and the upper bound in $\MPP$ are separate from the
formalized lower bound. The margin arguments in Section~\ref{sec:margin},
including \eqref{eq:mcreq} and Remark~\ref{rem:features}, are proved in
the paper only.

\subsection{The upper bound and the counterexample}

The file \texttt{SectionTwo.lean} proves the results of
Section~\ref{sec:upper} in the namespace \texttt{IPProof.Upper},
without a geometric hypothesis. The declaration
\texttt{proposition\_2\_3} gives, for $n\ge2$ and $0<\epsilon<1/2$,
a cost $C\le\sqrt{72/\epsilon}\sqrt{n\log n}$ and a perturbed margin
complexity at most $2^C$. The formal proof uses
$b=\lfloor\log n\rfloor$ and $k=\lfloor n/b\rfloor+1$,
allowing a padded final block. At error $1/3$ the protocol predicate
is definitionally equal to the one used for the lower bound.

The theorem \texttt{walsh\_counterexample} shows that for each
$c_2,c_3>0$ the proposed lower bound fails for all sufficiently large
$n$ at the integer budget $\lfloor c_2\,2^{2n}\rfloor$. Its proof
uses the exact value $\mc(H_n)=\sqrt{2^n}$ established in
\texttt{walsh\_margin}. Taking $c_1=1/2$ then gives
Corollary~\ref{cor:LS} in \texttt{not\_conjecture\_6\_1}.

To check the project, run \texttt{lake exe cache get} and
\texttt{lake build} in the directory containing \texttt{lakefile.toml}.
The files \texttt{IPProof.lean} and \texttt{SectionTwo.lean} print
the axioms of the main
declarations. They are \texttt{propext}, \texttt{Classical.choice},
and \texttt{Quot.sound}. The geometric hypothesis is an argument
to the lower-bound theorems and thus does not appear in this list.

\section*{Disclosure of AI assistance}
OpenAI ChatGPT assisted with drafting, literature searches, the
derivation and checking of the upper bound and its consequences,
and writing and testing the Lean formalization. The author takes
responsibility for the mathematical statements, arguments, citations,
and final contents of the manuscript.

\begingroup
\raggedright
\bibliographystyle{alpha}
\bibliography{randomized_pp_cc}
\endgroup
\end{document}